\documentclass[letterpaper]{article} 
\usepackage[preprint]{aaai2027}  
\usepackage[hyphens]{url}  
\usepackage{graphicx} 
\usepackage{natbib}  
\usepackage{caption} 
\usepackage{algorithm}
\usepackage{algorithmic}

\usepackage{newfloat}
\usepackage{listings}
\DeclareCaptionStyle{ruled}{labelfont=normalfont,labelsep=colon,strut=off} 
\floatstyle{ruled}
\newfloat{listing}{tb}{lst}{}
\floatname{listing}{Listing}

\usepackage{booktabs}

\copyrighttext{Accepted at the AAAI-27 Workshop on Neuro-Symbolic AI in Large Foundation Models (NeSy-FM), non-archival.}
\title{Beyond Fixed Rubrics: An LLM-Written Per-Problem Verifier for Math Diagrams}
\author{
    Shahrzad Esmat\textsuperscript{\rm 1},
    Sriram Chakaravarthy\textsuperscript{\rm 2},
    Sanyukta Tuti\textsuperscript{\rm 1},
    Aryan Mistry\textsuperscript{\rm 1},
    Kiran Byadarhaly\textsuperscript{\rm 2},
    Ali Jannesari\textsuperscript{\rm 3},
    Harish Kashyap\textsuperscript{\rm 1}
}
\affiliations{
    \textsuperscript{\rm 1}Pandita AI Inc., United States\\
    \textsuperscript{\rm 2}Pandita AI Inc., India\\
    \textsuperscript{\rm 3}Iowa State University, United States
}

\begin{document}

\maketitle

\begin{abstract}
Large language models (LLMs) are widely used in education, and they can now draw the diagrams for mathematics problems.
However, the bottleneck is verifying, at scale, that each diagram is correct.
Prior work such as DiagramIR uses a fixed rubric: it looks for the same properties, regardless of what the diagram shows or what the problem asks for.
We instead let an LLM write the checks for each problem, in three steps: it first lists the properties a correct diagram must have, then writes code for checking each property, and finally re-checks every property that the code reports as violated.
A diagram is rejected only when the code and the LLM both find a property violated.
But the properties and the code are themselves written by an LLM, and they can be wrong.
We test the checks that Claude Opus~5 writes for 225 school-geometry problems.
We borrow two tools from software verification: vacuity detection, which finds checks that pass on every diagram, and mutation testing, which asks whether a check passes a correct diagram and fails a wrong one.
We first build wrong diagrams by injecting errors into correct ones, and then keep only the 58 that our experts confirm to be wrong from a human perspective.
The experts also rate the properties, the code and the diagrams.
One in eight of the checks passes on every diagram we run it on.
The experts find only 5 of the 462 LLM-written properties wrong, but the code tests what its property says in only 27\% of the checks.
The LLM is far better at saying what to check than at writing the code that checks it.
Using Claude Opus~5, our verifier is significantly better than DiagramIR on correct and on wrong diagrams: it rejects 20\% of the correct diagrams drawn by GPT-5, GPT-5 mini and DeepSeek V4 Flash, while DiagramIR rejects 40\%, and it catches 57\% of our wrong diagrams, while DiagramIR catches 28\%.
\end{abstract}


\section{Introduction}
\label{sec:intro}

\begin{figure*}[t]
\centering
\includegraphics[width=0.935\textwidth]{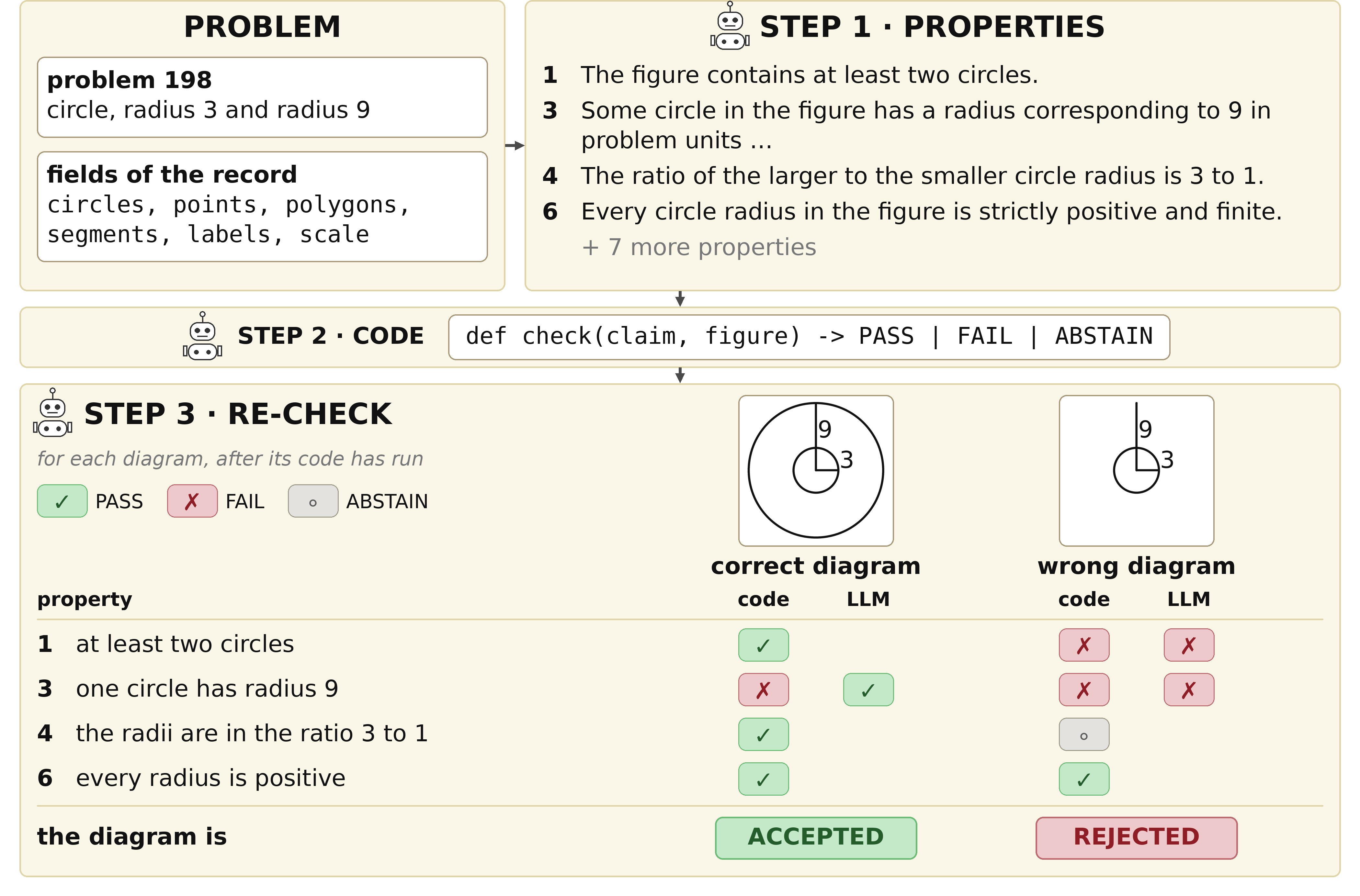}
\caption{Our verifier on one problem. From the text of the problem and a description of the fields of the record, the LLM lists the properties of a correct diagram (step 1) and writes code for each property (step 2). Both steps are done once for the problem. For each diagram, the code of every property runs on the record of the diagram, and the LLM re-checks every property that the code reports as violated (step 3). A diagram is rejected only if the code and the LLM both find a property violated. Shown with real verdicts: problem 198 with four of its eleven properties; its reference diagram; and one of our wrong diagrams, which we built from the reference by deleting the larger circle. Both diagrams are drawn from their records. The LLM column is filled only where the code returns FAIL: there a tick means that the LLM finds the property satisfied, and a cross that it finds the property violated. The seven properties that are not shown do not change either verdict.}
\label{fig:workflow}
\end{figure*}

Large language models (LLMs) are now used to draw the diagram for a mathematics problem from its text~\cite{malik2025mathematikz, lee2025textvisuals, zhang2026magicgeo, hu2026draw2think, kim2026geobuildbench}.
LLMs are increasingly adopted as tools for learning~\cite{kasneci2023chatgpt, labadze2023chatbots}, and teachers already ask an AI assistant to generate such diagrams~\cite{kumar2025diagramir}.
A wrong diagram teaches a wrong idea, so the diagrams must be checked automatically.

The closest prior work, DiagramIR~\cite{kumar2025diagramir}, translates the code of a diagram back into an intermediate representation and runs a fixed rubric over it.
The rubric is a list of pre-defined questions, for example whether shapes are closed and whether labels sit on the right elements.
DiagramIR applies the same questions to every diagram, without considering what each problem asks for or which properties must be checked for that particular problem.
A fixed rubric can only ask what its designer anticipated.
The scalable alternative is an LLM judge~\cite{zheng2023judging, chen2024mllmjudge}, an LLM asked directly whether the diagram is correct.
A judge has three weaknesses.
It returns one verdict for the whole diagram, and any reason it gives is free text that cannot be run or tested.
It needs a new LLM call for every diagram.
And a judge that looks at the image must read lengths and angles from pixels, and multimodal models are still unreliable at reading mathematical diagrams~\cite{lu2024mathvista, zhang2024mathverse}.

We instead let an LLM write a verifier for each problem, in three steps.
First, the LLM reads the problem and lists the properties that a correct diagram must have, such as a right angle at $B$ or a side of length 3.
Second, it writes code for checking each property.
The code does not look at the image.
It runs on a list of the diagram's parts and their measurements, which a reader program extracts from the diagram~\cite{seo2014diagram}.
A property together with its code is a check, and the verifier of a problem is its set of checks.
Third, the LLM re-checks every property that the code reports as violated.
If the LLM agrees for at least one property, the diagram is rejected.
If the LLM agrees for none, the diagram is accepted.
Every verdict belongs to one named property, and each check is code that can be tested on its own.
When no check fails, the diagram needs no LLM call: the code decides, and it gives the same verdict every time.
The LLM is called again only when the code reports a violated property.
And both the code and the LLM work on measured lengths and angles, not on pixels.

But checks written by an LLM can be wrong themselves.
Some checks fail on diagrams that are correct.
Other checks pass on every diagram that we run them on: there they catch no error, and a score that only counts how often checks pass makes them look perfect.
We therefore test the verifier.
We borrow two tools from software verification.
Vacuity detection~\cite{beer1997vacuity, kupferman2003vacuity} finds checks that pass on every diagram.
Mutation testing~\cite{demillo1978hints} asks whether a check passes a correct diagram and fails a wrong one.
For it, we first build wrong diagrams by injecting six kinds of error into correct ones, and then keep only the 58 that our human experts confirm to be wrong from a human perspective.
The experts also rate the properties, the code and the diagrams.

We test the checks that Claude Opus~5 writes for 225 school-geometry problems from the public set of DiagramIR.
We observe that one in eight of the checks passes on every diagram we run it on.
The experts find only 5 of the 462 LLM-written properties wrong, but the code tests what its property says in only 27\% of the checks.
We conclude that the LLM is far better at saying what to check than at writing the code that checks it.
Without the third step, the code decides alone: it rejects 61\% of the correct diagrams drawn by GPT-5, GPT-5 mini and DeepSeek V4 Flash.
A failed check alone therefore does not show that a diagram is wrong.
With the third step, our verifier is significantly better than DiagramIR on correct and on wrong diagrams.
It rejects 20\% of the correct diagrams, while DiagramIR rejects 40\%.
On our wrong diagrams, it catches 57\%, while DiagramIR catches 28\%, both using Claude Opus~5.

Our contributions are:

\begin{itemize}
    \item A verifier for mathematical diagrams that an LLM writes for each problem, in three steps: the properties, the code, and a re-check of every property that the code reports as violated. On wrong diagrams confirmed by human experts, it catches more than twice as many as the fixed rubric of DiagramIR.
    \item A way to test such a verifier: vacuity detection and mutation testing from software verification, and a study in which human experts rate the properties and the code separately.
    \item Data for this test: 58 expert-confirmed wrong diagrams with six kinds of error, and expert ratings of 462 properties, 240 pieces of code and 513 diagrams.
    \item The finding that the weak part of the verifier is its code, not its properties.
\end{itemize}

\section{Related Work}
\label{sec:related}

\paragraph{Evaluating generated diagrams.}
LLMs still make errors when they draw mathematical diagrams: on the MathemaTikZ benchmark, which has 3,793 diagrams with descriptions and TikZ code, the best of three LLMs reaches a success rate of 73.9\%~\cite{malik2025mathematikz}.
DiagramIR~\cite{kumar2025diagramir} evaluates LLM-generated TikZ diagrams with a fixed rubric of mathematical and spatial criteria: an LLM translates the TikZ code into an intermediate representation, and programmatic checks run on it.
Other metrics are also defined once for all diagrams.
DiagramEval~\cite{liang2025diagrameval} treats a diagram as a graph and scores node alignment and path alignment.
SciFlow-Bench~\cite{zhang2026sciflow} parses a generated image back into a graph and compares the graph with a ground-truth graph.
\citet{zhu2026svgloo} render an SVG with and without each element to measure its structure.
A second line of work builds correctness into the drawing: a formal language with a coordinate solver~\cite{wei2025geoloom, zhang2026magicgeo}, or an executable construction whose constraints can be verified~\cite{hu2026draw2think, kim2026geobuildbench}.
Our checks are instead written from the problem text, and they run on the finished diagram.

\paragraph{LLM judges and criteria written by LLMs.}
Strong LLM judges agree well with human preferences on text~\cite{zheng2023judging}.
But multimodal LLM judges show biases, hallucinated answers and inconsistent judgments~\cite{chen2024mllmjudge}, and multimodal LLMs still struggle to understand mathematical diagrams~\cite{lu2024mathvista, zhang2024mathverse}.
Recent work lets an LLM write the criteria of a judge for each input.
TICK~\cite{cook2024tick} turns an instruction into a checklist of yes/no questions for an LLM judge, and \citet{wang2026dynamicrubrics} generate rubrics for LLM judges at the level of the dataset and of the single instance, without human annotation.
RubricBench~\cite{zhang2026rubricbench} reports a substantial gap between rubrics written by models and rubrics written by humans.
Rubrics on Trial~\cite{yang2026rubricsontrial} tests whether a criterion is necessary: it compares synthetic responses that violate the criterion with edited responses that satisfy it.
Our properties are also written by an LLM for each input, but each one is first turned into code, and the LLM judges a property itself only when its code reports it as violated.

\paragraph{Checks written as code by an LLM.}
Closer to our verifier, several systems let an LLM write the check as a program.
VPEval~\cite{cho2023vpeval} lets a language model generate an evaluation program for each open-ended text-to-image prompt, and the program calls visual modules.
PROVE~\cite{prabhu2024prove} has an LLM write programs that verify question--answer pairs on a scene graph.
PAJAMA~\cite{huang2026pajama} distills the decision logic of an LLM judge into a committee of programs.
\citet{zhang2026weakverifiers} ask an LLM for many imperfect verifier programs for spatial layouts and learn how to combine them from about ten human-labelled layouts.
AutoPyVerifier~\cite{pezeshkpour2026autopyverifier} searches for a small set of LLM-written Python verifiers whose joint verdict matches labelled outputs.
Our verifier writes each check in two steps, the property first and then its code, so that every verdict names a property.
In a third step, the LLM re-checks every property that the code reports as violated, and this step needs no labelled examples.
We also test every check on its own, and for a sample of the checks experts rate whether the code tests what its property says.

\paragraph{Testing the checks.}
Our two tests come from software verification.
In model checking, a specification passes vacuously when it holds for a trivial reason: for example, ``if $A$ then $B$'' holds whenever $A$ never happens~\cite{beer1997vacuity, kupferman2003vacuity}.
We use the idea on a sample of diagrams: we look for checks that pass on every diagram that we run them on.
Mutation testing seeds small faults into a program on purpose and asks whether the tests detect them~\cite{demillo1978hints, jia2011mutation}.
Recent work applies both tools to what LLMs write for hardware and software verification.
\citet{hassan2024mutation} use mutation testing to assess LLM-generated invariants, \citet{krishnamurthy2026rtl} use mutation to reject weak and vacuous LLM-generated assertions, and VerusEval~\cite{wang2026veruseval} checks LLM-generated contracts for semantic triviality.
\citet{wang2026faithful} show that LLM-generated specifications can be weak or misled by the implementation, so that an incorrect program passes verification.
Injected defects are also used to test an evaluator of generated web pages~\cite{meng2026webrise}.
We apply the two tools to checks of generated diagrams, and we add an expert study that rates each property and its code separately.

\section{The Verifier}
\label{sec:verifier}

The verifier of a problem is built from the text of the problem, in three steps (Figure~\ref{fig:workflow}).
The first two steps are done once for the problem.
The third step is done for a single diagram, and only when a check fails on it.
We use Claude Opus~5 for all three steps, at temperature 1.0 for the first two and at temperature 0 for the third.
Of four LLMs that we compared, it lists the most properties, and its checks fail least often on their reference diagrams (Appendix~J).

\paragraph{The record of a diagram.}
Neither the code nor the LLM looks at the image.
A reader program opens the compiled PDF of a diagram and extracts a record of it.
Finding the elements of a diagram and their positions is known as diagram understanding~\cite{seo2014diagram}; our reader does it from the drawing commands that the PDF stores.
For a plane diagram, the record lists the points with their coordinates, the polygons as ordered lists of points, the segments, the text labels with their positions, the circles with centre and radius, and the scale of the diagram, which is the diagonal of the box around it.
For a solid that is built from cubes, the record lists the boxes that make up the solid, with whole-number positions and sizes.

\paragraph{Step 1: the properties.}
The LLM receives the text of the problem and a description of the fields of the record.
It does not receive a diagram.
It lists the properties that every correct diagram for this problem must have.
For each property it writes one sentence, the words of the problem that impose the property, the fields of the record that the property needs, a diagram that would violate it, and the conditions under which it can be decided.
We ask for the violating diagram on purpose: a property that no diagram can violate tests nothing.
The prompt does not say how many properties to list.
For example, for the problem ``triangle with base labeled 6 units and height labeled 4 units'' the LLM lists ten properties.
One of them says that a label with the text 6 sits nearest to the base, and the violating diagram that the LLM describes is a triangle whose only label 6 stands beside a slanted side.
In total the LLM lists 2,522 properties for 223 of our 225 problems, between 6 and 19 per problem, with a median of 11.
For two problems its answer could not be read, so they have no checks.

\paragraph{Step 2: the code.}
For each property, a separate call receives only the sentence of the property and the same description of the record.
It returns one Python function that takes the text of the problem and the record of a diagram.
The function returns one of three verdicts: PASS, FAIL or ABSTAIN.
ABSTAIN means that the record does not contain what the function needs, for example because a point that the property names is missing.
The prompt asks the code to compare lengths relative to the scale of the diagram, and to return FAIL only for a diagram that was measured and disagrees with the property.
We run each function with a time limit of two seconds, and we count a crash as ERROR.
A property together with its code is a check.

\paragraph{Step 3: the re-check.}
The code of a property can be wrong, so a failed check does not yet reject a diagram.
When at least one check returns FAIL on a diagram, the LLM is called once for this diagram.
It receives the text of the problem, the record of the diagram cut at 6,000 characters (Appendix~I), and the list of properties.
It answers for each property whether the record satisfies it, violates it, or does not allow a decision, and the prompt tells it to answer ``violated'' only when the record contradicts the property.
Let $c_p(d)$ be the verdict of the code of property $p$ on a diagram $d$, and $a_p(d)$ the answer of the LLM for $p$.
The verifier rejects $d$ if and only if, for some property $p$,
\begin{equation}
c_p(d) = \mathrm{FAIL} \quad\mbox{and}\quad a_p(d) = \mathrm{violated}.
\label{eq:verdict}
\end{equation}
An answer that cannot be read counts as no decision.
A diagram on which no check fails is accepted without an LLM call.
Appendix~J tests steps 1 and 2 in one call.

\paragraph{One piece of code per property.}
We use one piece of code per property: the first one that the LLM returned.
For 2,366 of the 2,522 properties this code runs.
The other 156 properties have no check, in 131 cases because the code was cut off at the limit of 8,000 tokens (Appendix~I).
Listing the properties cost \$18 and writing the code about \$245 for all 225 problems, which is about \$1.2 per problem, and one re-check costs about \$0.06.
We also asked for three pieces of code per property, to take a majority vote; the results are close, and Appendix~I compares the two settings.

\section{How We Test the Verifier}
\label{sec:testing}

A verifier can fail in two ways: it can reject a correct diagram, and it can accept a wrong one.
To measure both, we need diagrams that are known to be correct or wrong.
Ours come from three sources, and human experts decide which of them are correct (Table~\ref{tab:diagrams}).

\begin{table}[t]
\centering
\setlength{\tabcolsep}{2.5pt}
\begin{tabular}{lrrrr}
\toprule
Diagrams & Rated & Correct & Wrong & Undecided \\
\midrule
Reference diagrams & 128 & 85 & 40 & 3 \\
Built with an error & 95 & 34 & 58 & 3 \\
By three other LLMs & 216 & 189 & 24 & 3 \\
By Claude Opus~5 & 74 & 73 & 1 & 0 \\
\midrule
All & 513 & 381 & 123 & 9 \\
\bottomrule
\end{tabular}
\caption{The diagrams that the experts rated, and their verdicts after disagreements were settled. ``Correct'' includes four diagrams whose only defect is a label on the wrong element: the rubric of DiagramIR counts the place of a label as a spatial criterion and not as a mathematical one, and we follow it.}
\label{tab:diagrams}
\end{table}

\paragraph{Problems and reference diagrams.}
The public set of DiagramIR~\cite{kumar2025diagramir} has 398 pairs of a request that a teacher typed into an AI assistant and the TikZ diagram that the assistant generated for it.
We use the 225 pairs whose diagram our reader turns into a valid record: 202 plane diagrams (104 triangles, 73 rectangles and 25 circles) and 23 solids built from cubes (Appendix~I).
We call the request the problem, and its diagram the reference diagram.
A reference diagram was drawn by an LLM, so it can be wrong.
Our experts therefore re-checked 128 of them: all 88 on which an earlier human rating had found a fault (Appendix~I), and a random sample of 40 of the other 137.

\paragraph{Vacuity detection.}
We run every check on six diagrams: the reference diagram of its own problem, and the reference diagrams of the next five problems in the set, which were drawn for other problems.
A check that returns PASS on all six is \emph{vacuous}: it does not tell the diagram of its problem apart from the five others.
We apply this test to all 2,366 checks.

\paragraph{Mutation testing.}
Mutation testing needs wrong diagrams in which the error is known.
A program edits the TikZ code of a reference diagram on which no earlier rating had found a fault, and injects one error.
There are six kinds of error: a labelled length or a labelled angle that does not match the drawing, a broken property that the problem states (such as a right angle), an outline that is not closed, a label on the wrong element, and a missing or extra element.
We keep an edit only if the new diagram compiles, the targeted property has changed, and every other property that the problem states is unchanged.
No check runs during this selection.
This gives 95 wrong diagrams, built from 65 reference diagrams.
An injected error can be too small for a person to see, or it can leave the diagram acceptable for the problem.
So the experts rate all 95, mixed with the other diagrams and without knowing where a diagram comes from.
They confirm 58 as wrong, and our main results use these 58 (all 95 are in Appendix~B).

\paragraph{Diagrams drawn by other LLMs.}
We also test the verifier on the errors that LLMs make themselves.
GPT-5, GPT-5 mini and DeepSeek V4 Flash each drew a TikZ diagram for each of the 225 problems.
Of the 675 diagrams, 628 compile, and our reader returns a valid record for 561, all of them plane diagrams.
The experts rated a sample of 216, 72 per model, and every rate on this set is weighted back to the 561 (Appendix~I).
The experts also rated 74 diagrams that Claude Opus~5 drew.
Only one of them is wrong, and Opus~5 also writes the verifier, so we report this set in Appendix~C.

\paragraph{The expert study.}
Two experts trained in computer science (one master's level, one bachelor's level), who both read Python, did three tasks, in this order.
They took no part in building the verifier, and they saw no verdict of any method, no model name and no source of an item.
First, for a sample of 40 problems, the expert wrote down what a correct diagram must show, and then rated each of the 462 properties that the LLM had listed as correct and necessary, over-specific, wrong or ambiguous.
Second, the expert looked at the image of each of the 513 diagrams of Table~\ref{tab:diagrams}, shown in one mixed order, and judged whether it is mathematically correct for its problem.
Third, the expert read the code of a check and decided whether it tests exactly what its property says; we call such code \emph{faithful}.
This task has 240 pieces of code for a sample of 120 properties: for each property, one piece by Claude Opus~5 and, for comparison, one by GPT-5 mini.
We report the pieces by Opus~5 here, and those by GPT-5 mini in Appendix~D.
Each expert read 150 pieces, and 60 of them were in common.
This overlap is by design: it lets us measure how often the two experts agree.

A PhD student in computer science who is not an author settled the cases in which the experts differ: 170 properties and 96 diagrams (Appendix~I).
This person saw the item and both answers, but neither the source of the item nor any verdict.
With the verdicts of each expert alone, the comparisons with DiagramIR come out the same (Appendix~F).
The experts agree on 82\% of the diagrams (Cohen's $\kappa = 0.55$, 95\% interval 0.47 to 0.62), on 63\% of the properties ($\kappa = 0.17$, 0.09 to 0.24) and on 72\% of the 60 pieces of code ($\kappa = 0.34$, 0.07 to 0.59).
The 17 pieces of code on which they disagree were not settled, and they count as undecided.
One expert replaced a person whose answers we excluded (Appendix~G).

\paragraph{Baselines and counting.}
We compare the verifier with two baselines and with two reduced versions of itself.
For DiagramIR, we run the released evaluator with Claude Opus~5 as the LLM that translates the TikZ code; a diagram is rejected when at least one of its eight checks fails (Appendix~B), which is DiagramIR's own rule.
The LLM judge is one call to Claude Opus~5 at temperature 0 with the problem and the record, cut at 6,000 characters.
It does not see the image, so it reads the same measurements as the verifier (Appendix~B has a judge that sees the image).
It answers correct or incorrect, and its prompt says to answer incorrect only if the record contradicts the problem.
Without the third step, the verifier rejects a diagram when at least one check fails.
Without the code, the LLM decides every property, and a diagram is rejected when at least one property is violated.

For every method we report the share of the correct diagrams that it rejects and the share of the wrong diagrams that it rejects.
For a wrong diagram that we built, we also know the correct diagram that it was built from.
A method that rejects both has not found the error, so a wrong diagram counts as caught only if the method treats the two differently.
We count in two ways.
Per check, a wrong diagram $d^-$ that we built from the correct diagram $d^+$ is caught if, for some property $p$,
\begin{equation}
c_p(d^+) = \mathrm{PASS} \quad\mbox{and}\quad c_p(d^-) = \mathrm{FAIL}.
\label{eq:caught}
\end{equation}
For the full verifier (Equation~\ref{eq:verdict}) we also require $a_p(d^-) = \mathrm{violated}$ and $a_p(d^+) \neq \mathrm{violated}$.
For the version without code, the LLM must find a property satisfied on the correct diagram and violated on the wrong one.
DiagramIR is counted in the same way as our checks, with its eight checks.
Per diagram, a method catches the wrong diagram if it accepts the correct diagram and rejects the wrong one.
The judge gives one verdict for a diagram, so only the second count applies to it.
Three of the 58 wrong diagrams cannot be read by our reader, because the error opens the outline; they count as not caught for every method except DiagramIR, which reads the TikZ code.

\section{Results}
\label{sec:results}

\begin{figure*}[t]
\centering
\includegraphics[width=0.92\textwidth]{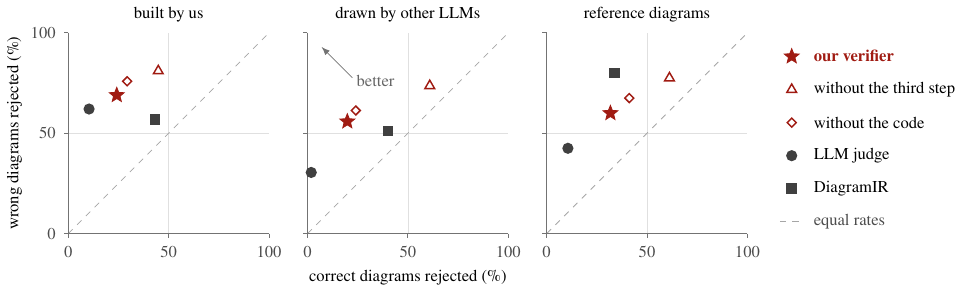}
\caption{Every method on the three sets of diagrams. A point shows the share of the correct diagrams that a method rejects (lower is better) and the share of the wrong diagrams that it rejects (higher is better). On the dashed line the two shares are equal. Left: the 58 confirmed wrong diagrams that we built, together with the correct diagrams that they were built from. Middle and right: the rates of Table~\ref{tab:results}. All methods use Claude Opus~5.}
\label{fig:compare}
\end{figure*}

Table~\ref{tab:results} gives the rates of all methods, and Figure~\ref{fig:compare} shows them.
Ranges in brackets are 95\% intervals.

\begin{table*}[t]
\centering
\begin{tabular}{lcccccc}
\toprule
 & \multicolumn{2}{c}{Wrong diagrams that we built} & \multicolumn{2}{c}{Diagrams of three other LLMs} & \multicolumn{2}{c}{Reference diagrams} \\
 & \multicolumn{2}{c}{caught ($\uparrow$)} & \multicolumn{2}{c}{rejected} & \multicolumn{2}{c}{rejected} \\
\cmidrule(lr){2-3}\cmidrule(lr){4-5}\cmidrule(lr){6-7}
Method & per check & per diagram & correct ($\downarrow$) & wrong ($\uparrow$) & correct ($\downarrow$) & wrong ($\uparrow$) \\
\midrule
Our verifier & 57 [44, 69] & 47 [34, 59] & 20 [15, 26] & 56 [36, 74] & 32 [23, 42] & 60 [45, 74] \\
\quad without the third step & 60 [47, 72] & 40 [28, 53] & 61 [57, 65] & 74 [56, 89] & 61 [51, 71] & 78 [62, 88] \\
\quad without the code & 72 [60, 82] & 48 [36, 61] & 24 [18, 30] & 61 [42, 79] & 41 [31, 52] & 68 [52, 80] \\
LLM judge & -- & 50 [38, 62] & 2 [0, 4] & 30 [13, 49] & 11 [6, 19] & 43 [29, 58] \\
DiagramIR & 28 [18, 40] & 19 [11, 31] & 40 [34, 47] & 51 [30, 71] & 34 [24, 44] & 80 [65, 90] \\
\bottomrule
\end{tabular}
\caption{All methods use Claude Opus~5. Rates are in percent, with 95\% intervals in brackets. Left: the share of the 58 wrong diagrams that we built that a method catches. Middle and right: the share of the correct diagrams that a method rejects and the share of the wrong diagrams that it rejects. The experts found 189 correct and 24 wrong diagrams among those of the three other LLMs, where the rates are weighted, and 85 correct and 40 wrong reference diagrams. DiagramIR has a result for 83 of the 85 correct reference diagrams. Appendix~A gives the counts, and Appendix~E the agreement of each method with the experts.}
\label{tab:results}
\end{table*}

\paragraph{Few properties are wrong.}
After the disagreements were settled, the experts rate 5 of the 462 properties as wrong.
Weighted by kind of shape to all 225 problems, 88\% of the properties are correct and necessary [84, 92], 9\% are over-specific, 2\% are ambiguous and 1\% are wrong.
The two experts differ on what is necessary: one rates 91\% of the properties as correct and necessary, the other 61\%.
Only 3 of their 170 disagreements are about whether a property is wrong.
Each expert alone finds at most 1\% of the properties wrong.
The properties cover 65\% of the items that the experts wrote on their own lists (52\% for one expert and 78\% for the other).

\paragraph{The code often does not test its property.}
The experts rate only 27\% [19, 37] of the pieces of code by Claude Opus~5 as faithful (25\% to 33\% with the undecided pieces, Appendix~I).
In the 81 pieces that are not faithful, the experts most often mark wrong logic (44 pieces), an ABSTAIN where the code could decide (42), a test on the wrong objects (38) and a wrong tolerance for measured values (23).
The experts read one of the three pieces of code that we asked for (Appendix~I); it is the first piece, which our verifier uses, for 28 of the 120 properties.
Of these 28 pieces, 4 are faithful.
A piece that returns FAIL on the reference diagram of its own problem is more often not faithful: 17 of the 19 such pieces, against 50 of the 76 decided pieces that return PASS.
The share of properties that are rated as not correct and necessary is 4 points higher when the check fails on its reference diagram, with an interval that includes zero [$-$6, 15].

\paragraph{One check in eight is vacuous.}
Of the 2,366 checks, 309 pass on all six diagrams: 13.1\% [11.8, 14.5].
The share falls when a check is run on more diagrams (Figure~\ref{fig:vacuity}, Appendix~H; with the third step, Appendix~I).
For 230 of the 309, the LLM without code also finds the property satisfied on all six diagrams.
These are general properties, such as ``The figure contains a polygon with exactly three vertices (a triangle).''
So most vacuous checks come from a property that many diagrams satisfy, not from broken code.

\paragraph{Without the third step.}
Without the third step, the code decides alone.
It rejects 61\% [57, 65] of the correct diagrams drawn by the other LLMs and 52 of the 85 correct reference diagrams.
A problem has about eleven checks, and one piece of code that is not faithful is enough to reject a correct diagram.
Among the diagrams of the other LLMs, 14.1\% of those on which a check fails are wrong, against 8.4\% of those on which no check fails; the interval of the difference includes zero (5.7 points [$-$2.8, 14.0]).
A failed check alone does not show that a diagram is wrong.

\paragraph{With the third step.}
The full verifier rejects 20\% [15, 26] of the correct diagrams drawn by the other LLMs, a third of the rate of the code alone.
It rejects 56\% [36, 74] of the wrong ones, where the code alone rejects 74\% [56, 89].
The LLM is called for the 62\% of these diagrams on which a check fails.
Of the 58 wrong diagrams that we built, the verifier catches 33 per check (57\% [44, 69]) and 27 per diagram.

\begin{table}[t]
\centering
\setlength{\tabcolsep}{3pt}
\begin{tabular}{lrrrrr}
\toprule
Kind of error & Built & Conf. & Ours & DIR & Judge \\
\midrule
Labelled length & 19 & 8 & 5 & 0 & 3 \\
Labelled angle & 4 & 1 & 1 & 0 & 0 \\
Stated property & 17 & 11 & 9 & 2 & 7 \\
Open outline & 18 & 16 & 5 & 12 & 4 \\
Label on wrong element & 14 & 4 & 1 & 0 & 1 \\
Missing or extra element & 23 & 18 & 12 & 2 & 14 \\
\midrule
All & 95 & 58 & 33 & 16 & 29 \\
\bottomrule
\end{tabular}
\caption{The wrong diagrams that we built, by kind of error: how many we built, how many the experts confirmed as wrong (Conf.), and how many of these are caught by our verifier and by DiagramIR (DIR) per check (Equation~\ref{eq:caught}), and by the judge per diagram. The judge has no count per check; per diagram, ours catches 27 and DiagramIR 11.}
\label{tab:kinds}
\end{table}

\paragraph{Against DiagramIR.}
On the wrong diagrams that we built, the verifier catches twice as many as DiagramIR: 33 against 16 per check (exact McNemar test, \mbox{$p = .008$}) and 27 against 11 per diagram (\mbox{$p = .003$}).
Figure~\ref{fig:compare} (left) and Appendix~B give the rates without this pairing.
On the diagrams of the other LLMs, it rejects half as many correct diagrams, 20\% against 40\% (\mbox{$p < .001$}), and as many wrong ones (11 of the 24 each).
On the reference diagrams, the two methods reject about a third of the correct ones (32\% and 34\%), and DiagramIR rejects more of the wrong ones, 32 against 24 of the 40; this difference is not significant (\mbox{$p = .12$}).
By kind of error (Table~\ref{tab:kinds}), DiagramIR catches more open outlines, 12 against 5 of the 16, because one of its eight checks tests whether shapes are closed.
Our verifier catches more diagrams of every other kind.

\paragraph{Against the LLM judge.}
The judge rejects fewer correct diagrams, and the verifier rejects more wrong ones.
Over the two sets that we did not build, the judge rejects 13 of the 274 correct diagrams and the verifier 60 (\mbox{$p < .001$}); of the 64 wrong diagrams, the judge rejects 24 and the verifier 35 (\mbox{$p = .013$}).
On the wrong diagrams that we built, the two are level: the judge catches 29 of the 58 per diagram and the verifier 27 (\mbox{$p = .80$}).
Among the diagrams of the other LLMs, 69\% of those that the judge rejects are wrong, against 28\% for the verifier (Appendix~E).
So the choice between them depends on which mistake costs more: a wrong diagram that is accepted, or a correct one that is rejected.

\paragraph{Without the code.}
Without the code, the LLM decides every property.
The full verifier can only reject a diagram that this version also rejects, because each of its rejections needs the answer ``violated'' of the LLM.
So without the code more diagrams are rejected, wrong ones and correct ones (Table~\ref{tab:results}), and more of the wrong diagrams that we built are caught per check: 42 against 33 of the 58 (\mbox{$p = .004$}).
Over the two sets that we did not build, the code removes 18 of the 78 rejections of correct diagrams and 5 of the 40 rejections of wrong ones; the two shares do not differ significantly (Fisher's exact test, \mbox{$p = .22$}).
With the same properties, the code alone rejects 61\% of the correct diagrams of the other LLMs, and the LLM alone 24\%.
So most rejections of correct diagrams by the code come from the code and not from the properties, which agrees with the ratings of the experts.

\section{Limitations}
\label{sec:limits}

There are several limitations to our work.
First, the verifier checks only what its properties state, and these properties miss part of what the experts list.
Second, the verifier does not look at the image: it depends on a reader that extracts a record from the drawing commands of a PDF, and what the reader cannot read cannot be verified.
Third, all problems come from one source, the set of DiagramIR, and they show triangles, rectangles, circles and solids built from cubes; other topics need validation.
Fourth, our sets of wrong diagrams are small, and the reference diagrams that the experts re-checked are mostly those on which an earlier rating had found a fault, so the rates on that set do not describe all reference diagrams.
Also, the agreement of the two experts is low on the properties and on the code.
Finally, the verifier is not better than DiagramIR on the reference diagrams or on the wrong diagrams of the other LLMs.
Compared with an LLM judge, it rejects more correct diagrams and is not cheaper (Appendix~I).
Future work should repair the code and try problems from other sources.

\section{Conclusion}
\label{sec:conclusion}

In this paper we introduced a verifier for mathematical diagrams that an LLM writes for each problem: it lists the properties of a correct diagram, writes code for each property, and re-checks every property that the code reports as violated.
Each check is code for one named property, so we could test the verifier itself: with vacuity detection, with mutation testing and with human experts.
We found that the LLM is far better at saying what to check than at writing the code that checks it: the experts find few of the properties wrong, but the code tests what its property says in only 27\% of the checks.
The re-check lowers the share of correct diagrams of other LLMs that are rejected from 61\% to 20\%.
Our verifier is then significantly better than DiagramIR on correct and on wrong diagrams: it rejects half as many of these correct diagrams (20\% against 40\%), and it catches twice as many of the wrong diagrams that we built (57\% against 28\%).

\bibliography{aaai2027,nesyfm}

@String(AAAI  = {AAAI})

@inproceedings{wei2025geoloom,
  title     = {{GeoLoom}: High-Quality Geometric Diagram Generation from Textual Input},
  author    = {Wei, Xiaojing and Zhang, Ting and He, Wei and Wang, Jingdong and Huang, Hua},
  booktitle = {International Conference on Machine Learning},
  pages     = {134253--134274},
  year      = {2026}
}

@article{kim2026geobuildbench,
  title   = {{GeoBuildBench}: A Benchmark for Interactive and Executable Geometry Construction from Natural Language},
  author  = {Kim, Jinwoong and Yang, Rui and Zhang, Huishuai},
  journal = {arXiv preprint arXiv:2605.13167},
  year    = {2026}
}

@article{hu2026draw2think,
  title   = {{Draw2Think}: Harnessing Geometry Reasoning through Constraint Engine Interaction},
  author  = {Hu, Juncheng and Du, Jiawei and Zhang, Xin and Zhou, Joey Tianyi},
  journal = {arXiv preprint arXiv:2605.20743},
  year    = {2026}
}

@article{zhang2026magicgeo,
  title   = {{MagicGeo}: Training-Free Text-Guided Geometric Diagram Generation},
  author  = {Zhang, Ting and Wang, Junxiao and Yu, Heng and Xie, Qunyi and Wang, Jingdong and Huang, Hua},
  journal = {Graphical Models},
  volume  = {145},
  pages   = {101331},
  year    = {2026},
  doi     = {10.1016/j.gmod.2026.101331}
}

@inproceedings{kumar2025diagramir,
  title     = {{DiagramIR}: An Automatic Pipeline for Educational Math Diagram Evaluation},
  author    = {Kumar, Vishal and Mishra, Shubhra and Hao, Rebecca and Malik, Rizwaan and Broman, David and Demszky, Dorottya},
  booktitle = {NeurIPS 2025 Workshop on Mathematical Reasoning and AI (MATH-AI)},
  year      = {2025},
  note      = {{arXiv}:2511.08283}
}

@inproceedings{liang2025diagrameval,
  title     = {Evaluating {LLM}-Generated Diagrams as Graphs},
  author    = {Liang, Chumeng and You, Jiaxuan},
  booktitle = {Proceedings of the 2025 Conference on Empirical Methods in Natural Language Processing},
  pages     = {12678--12690},
  address   = {Suzhou, China},
  publisher = {Association for Computational Linguistics},
  year      = {2025},
  doi       = {10.18653/v1/2025.emnlp-main.640},
  url       = {https://aclanthology.org/2025.emnlp-main.640/}
}

@inproceedings{zhang2026sciflow,
  title     = {{SciFlow-Bench}: Evaluating Structure-Aware Scientific Diagram Generation via Inverse Parsing},
  author    = {Zhang, Tong and Lin, Honglin and Liu, Zhou and Chen, Chong and Zhang, Wentao},
  booktitle = {Annual Meeting of the Association for Computational Linguistics},
  pages     = {17747--17765},
  year      = {2026},
  doi       = {10.18653/v1/2026.acl-long.807},
  url       = {https://aclanthology.org/2026.acl-long.807/}
}

@article{zhu2026svgloo,
  title   = {Structural Evaluation Metrics for {SVG} Generation via Leave-One-Out Analysis},
  author  = {Zhu, Haonan and Deganutti, Adrienne and Hirsch, Elad and Mehta, Purvanshi},
  journal = {arXiv preprint arXiv:2604.08809},
  year    = {2026}
}

@article{wang2026dynamicrubrics,
  title   = {Generating and Refining Dynamic Evaluation Rubrics for {LLM}-as-a-Judge},
  author  = {Wang, Zijie and Blanco, Eduardo},
  journal = {arXiv preprint arXiv:2605.30568},
  year    = {2026}
}

@inproceedings{zhang2026rubricbench,
  title     = {{RubricBench}: Aligning Model-Generated Rubrics with Human Standards},
  author    = {Zhou, Junyi and Zhang, Qiyuan and Wang, Yufei and Lyu, Fuyuan and Ming, Yidong and Xu, Can and Sun, Qingfeng and Zheng, Kai and Kang, Peng and Liu, Xue and Ma, Chen},
  booktitle = {Annual Meeting of the Association for Computational Linguistics},
  pages     = {31179--31200},
  year      = {2026},
  doi       = {10.18653/v1/2026.acl-long.1439},
  url       = {https://aclanthology.org/2026.acl-long.1439/}
}

@article{yang2026rubricsontrial,
  title   = {Rubrics on Trial: Evolving Rubrics from a Single Query via Synthetic Pairwise Evidence},
  author  = {Haocheng Yang and Licheng Pan and Yuan Lu and Xiaoxi Li and Zhichao Chen and Chunyuan Zheng and Shuai Shao and Haoxuan Li and Hao Wang and Kun Zhang},
  journal = {arXiv preprint arXiv:2607.15092},
  year    = {2026}
}

@article{huang2026pajama,
  title   = {Codifying the Judge: Scalable Evaluation via Program Distillation},
  author  = {Huang, Tzu-Heng and Qiu, Shengqi and Sala, Frederic},
  journal = {arXiv preprint arXiv:2607.22561},
  year    = {2026}
}

@inproceedings{meng2026webrise,
  title     = {{WebRISE}: Requirement-Induced State Evaluation for {MLLM}-Generated Web Artifacts},
  author    = {Meng, Yuxin and Suo, Yuhan and Wang, Junjie and Sun, Yuhan and Yu, Yiyao and Zhang, Ruixu and Hu, Ruining and Wang, Yubin and Ruan, Shouwei and Wang, Bin and Zhang, Yuxiang and Yang, Yujiu},
  booktitle = {Conference on Empirical Methods in Natural Language Processing},
  pages     = {12360--12385},
  year      = {2026},
  doi       = {10.18653/2026.emnlp-main.537},
  url       = {https://aclanthology.org/2026.emnlp-main.537/}
}

@inproceedings{zheng2023judging,
  title     = {Judging {LLM}-as-a-Judge with {MT}-Bench and Chatbot Arena},
  author    = {Zheng, Lianmin and Chiang, Wei-Lin and Sheng, Ying and Zhuang, Siyuan and Wu, Zhanghao and Zhuang, Yonghao and Lin, Zi and Li, Zhuohan and Li, Dacheng and Xing, Eric P. and Zhang, Hao and Gonzalez, Joseph E. and Stoica, Ion},
  booktitle = {Advances in Neural Information Processing Systems (NeurIPS) Datasets and Benchmarks Track},
  year      = {2023},
  note      = {{arXiv}:2306.05685}
}

@inproceedings{seo2014diagram,
  title     = {Diagram Understanding in Geometry Questions},
  author    = {Seo, Min Joon and Hajishirzi, Hannaneh and Farhadi, Ali and Etzioni, Oren},
  booktitle = {AAAI Conference on Artificial Intelligence},
  year      = {2014}
}

@article{kasneci2023chatgpt,
  title   = {{ChatGPT} for Good? On Opportunities and Challenges of Large Language Models for Education},
  author  = {Kasneci, Enkelejda and Se{\ss}ler, Kathrin and K{\"u}chemann, Stefan and Bannert, Maria and Dementieva, Daryna and Fischer, Frank and Gasser, Urs and Groh, Georg and G{\"u}nnemann, Stephan and H{\"u}llermeier, Eyke and others},
  journal = {Learning and Individual Differences},
  volume  = {103},
  pages   = {102274},
  year    = {2023}
}

@article{labadze2023chatbots,
  title   = {Role of {AI} Chatbots in Education: Systematic Literature Review},
  author  = {Labadze, Lasha and Grigolia, Maya and Machaidze, Lela},
  journal = {International Journal of Educational Technology in Higher Education},
  volume  = {20},
  number  = {1},
  pages   = {56},
  year    = {2023}
}

@inproceedings{malik2025mathematikz,
  title     = {{MathemaTikZ}: A Dataset and Benchmark for Mathematical Diagram Generation},
  author    = {Malik, Rizwaan and Hao, Rebecca Li and Kacholia, Ritika and Demszky, Dorottya},
  booktitle = {Proceedings of the Twelfth ACM Conference on Learning @ Scale},
  pages     = {95--104},
  year      = {2025},
  doi       = {10.1145/3698205.3729558}
}

@inproceedings{lee2025textvisuals,
  title     = {From Text to Visuals: Using {LLM}s to Generate Math Diagrams with Vector Graphics},
  author    = {Lee, Jaewook and Lee, Jeongah and Feng, Wanyong and Lan, Andrew},
  booktitle = {International Conference on Artificial Intelligence in Education},
  pages     = {336--349},
  publisher = {Springer},
  year      = {2025}
}

@inproceedings{chen2024mllmjudge,
  title     = {{MLLM}-as-a-Judge: Assessing Multimodal {LLM}-as-a-Judge with Vision-Language Benchmark},
  author    = {Chen, Dongping and Chen, Ruoxi and Zhang, Shilin and Wang, Yaochen and Liu, Yinuo and Zhou, Huichi and Zhang, Qihui and Wan, Yao and Zhou, Pan and Sun, Lichao},
  booktitle = {International Conference on Machine Learning},
  year      = {2024}
}

@inproceedings{lu2024mathvista,
  title     = {{MathVista}: Evaluating Mathematical Reasoning of Foundation Models in Visual Contexts},
  author    = {Lu, Pan and Bansal, Hritik and Xia, Tony and Liu, Jiacheng and Li, Chunyuan and Hajishirzi, Hannaneh and Cheng, Hao and Chang, Kai-Wei and Galley, Michel and Gao, Jianfeng},
  booktitle = {International Conference on Learning Representations},
  year      = {2024},
  note      = {{arXiv}:2310.02255}
}

@inproceedings{zhang2024mathverse,
  title     = {{MathVerse}: Does Your Multi-Modal {LLM} Truly See the Diagrams in Visual Math Problems?},
  author    = {Zhang, Renrui and Jiang, Dongzhi and Zhang, Yichi and Lin, Haokun and Guo, Ziyu and Qiu, Pengshuo and Zhou, Aojun and Lu, Pan and Chang, Kai-Wei and Qiao, Yu and Gao, Peng and Li, Hongsheng},
  booktitle = {European Conference on Computer Vision},
  year      = {2024},
  note      = {{arXiv}:2403.14624}
}

@inproceedings{beer1997vacuity,
  title     = {Efficient Detection of Vacuity in {ACTL} Formulas},
  author    = {Beer, Ilan and Ben-David, Shoham and Eisner, Cindy and Rodeh, Yoav},
  booktitle = {Computer Aided Verification (CAV)},
  series    = {Lecture Notes in Computer Science},
  pages     = {279--290},
  publisher = {Springer},
  year      = {1997},
  doi       = {10.1007/3-540-63166-6_28}
}

@article{kupferman2003vacuity,
  title   = {Vacuity Detection in Temporal Model Checking},
  author  = {Kupferman, Orna and Vardi, Moshe Y.},
  journal = {International Journal on Software Tools for Technology Transfer},
  volume  = {4},
  number  = {2},
  pages   = {224--233},
  year    = {2003},
  doi     = {10.1007/s100090100062}
}

@article{demillo1978hints,
  title   = {Hints on Test Data Selection: Help for the Practicing Programmer},
  author  = {DeMillo, R. A. and Lipton, R. J. and Sayward, F. G.},
  journal = {Computer},
  volume  = {11},
  number  = {4},
  pages   = {34--41},
  year    = {1978},
  doi     = {10.1109/C-M.1978.218136}
}

@inproceedings{cho2023vpeval,
  title   = {Visual Programming for Text-to-Image Generation and Evaluation},
  author  = {Jaemin Cho and Abhay Zala and Mohit Bansal},
  booktitle = {Advances in Neural Information Processing Systems (NeurIPS)},
  note    = {{arXiv}:2305.15328},
  year    = {2023}
}

@inproceedings{prabhu2024prove,
  title     = {Trust but Verify: Programmatic {VLM} Evaluation in the Wild},
  author    = {Prabhu, Viraj and Purushwalkam, Senthil and Yan, An and Xiong, Caiming and Xu, Ran},
  booktitle = {IEEE/CVF International Conference on Computer Vision},
  pages     = {3258--3267},
  year      = {2025}
}

@article{zhang2026weakverifiers,
  title   = {Aggregating {LLM}-Based Weak Verifiers for Spatial Layout Generation},
  author  = {Sharon Zhang and R. Kenny Jones and Jiajun Wu and Maneesh Agrawala},
  journal = {arXiv preprint arXiv:2606.05268},
  year    = {2026}
}

@article{pezeshkpour2026autopyverifier,
  title   = {{AutoPyVerifier}: Learning Compact Executable Verifiers for Large Language Model Outputs},
  author  = {Pouya Pezeshkpour and Estevam Hruschka},
  journal = {arXiv preprint arXiv:2604.22937},
  year    = {2026}
}

@article{cook2024tick,
  title   = {{TICKing} All the Boxes: Generated Checklists Improve {LLM} Evaluation and Generation},
  author  = {Jonathan Cook and Tim Rockt{\"a}schel and Jakob Foerster and Dennis Aumiller and Alex Wang},
  journal = {arXiv preprint arXiv:2410.03608},
  year    = {2024}
}

@inproceedings{krishnamurthy2026rtl,
  title     = {Closing the Loop on {LLM}-Generated {RTL} Assertions with Quality-Aware Formal Verification},
  author    = {Ramesh Krishnamurthy and Danial Chitnis and Themis Prodromakis},
  booktitle = {Symposium on Integrated Circuits and Systems Design (SBCCI)},
  pages     = {1--5},
  year      = {2026},
  doi       = {10.1109/SBCCI69725.2026.11706772}
}

@article{wang2026veruseval,
  title   = {{VerusEval}: Evaluating {LLM}-Generated Verus Specifications Beyond Verifier Acceptance},
  author  = {Ding Wang and Chao Jiang and Dugang Liu and Zhiwu Xu and Cheng Wen and Zhong Ming and Yuwei Liu and Xinyi Wan and Lin Huang},
  journal = {arXiv preprint arXiv:2610.26464},
  year    = {2026}
}

@article{wang2026faithful,
  title   = {Are {LLM}-Generated Formal Specifications Faithful to Their Requirements? A Study on Bimodal Formal Specification Generation},
  author  = {Wenhan Wang and Shiming Chen and Zeyu Sun and Shenghua Feng},
  journal = {arXiv preprint arXiv:2610.32053},
  year    = {2026}
}

@inproceedings{hassan2024mutation,
  title     = {{LLM}-Guided Formal Verification Coupled with Mutation Testing},
  author    = {Muhammad Hassan and Sallar Ahmadi-Pour and Khushboo Qayyum and Chandan Kumar Jha and Rolf Drechsler},
  booktitle = {Design, Automation \& Test in Europe Conference \& Exhibition (DATE)},
  pages     = {1--2},
  year      = {2024},
  doi       = {10.23919/DATE58400.2024.10546729}
}

@article{jia2011mutation,
  title   = {An Analysis and Survey of the Development of Mutation Testing},
  author  = {Yue Jia and Mark Harman},
  journal = {IEEE Transactions on Software Engineering},
  volume  = {37},
  number  = {5},
  pages   = {649--678},
  year    = {2011},
  doi     = {10.1109/TSE.2010.62}
}

\appendix

\section{Appendix A: Counts for Table~\ref{tab:results}}
\label{app:counts}

Table~\ref{tab:counts} gives the counts behind the rates of Table~\ref{tab:results}.
For the diagrams of the three other LLMs the rates are weighted, and their intervals come from 10,000 bootstrap samples.
All other intervals are Wilson intervals.
The $p$-values are not corrected for the number of tests.

\begin{table}[!ht]
\centering
\small
\setlength{\tabcolsep}{2.5pt}
\begin{tabular}{lrrrrr}
\toprule
 & Ours & No step 3 & No code & Judge & DIR \\
\midrule
\multicolumn{6}{l}{Wrong diagrams that we built (58)} \\
\quad caught per check & 33 & 35 & 42 & -- & 16 \\
\quad caught per diagram & 27 & 23 & 28 & 29 & 11 \\
\addlinespace
\multicolumn{6}{l}{Diagrams of three other LLMs} \\
\quad correct rejected (189) & 33 & 97 & 43 & 4 & 68 \\
\quad wrong rejected (24) & 11 & 16 & 13 & 7 & 11 \\
\addlinespace
\multicolumn{6}{l}{Reference diagrams} \\
\quad correct rejected (85) & 27 & 52 & 35 & 9 & 28 \\
\quad wrong rejected (40) & 24 & 31 & 27 & 17 & 32 \\
\bottomrule
\end{tabular}
\caption{The counts behind Table~\ref{tab:results}, for our verifier (Ours), its versions without the third step (No step 3) and without the code (No code), the LLM judge and DiagramIR (DIR). The number of diagrams in each group is in brackets. The counts for the diagrams of the three other LLMs are not weighted. DiagramIR has a result for 83 of the 85 correct reference diagrams.}
\label{tab:counts}
\end{table}

\section{Appendix B: The Wrong Diagrams That We Built}
\label{app:built}

Of the 95 wrong diagrams, 33 are triangles, 29 are rectangles, 16 are circles and 17 are solids.
In 55 of them the error is an open outline, a label on the wrong element, or a missing or extra element.
In the other 40 the error changes a length, an angle or a stated property: by about 5\% in 7 diagrams, by 10\% in 15, by 25\% in 14 and by 50\% in 4.
On all 95 diagrams, confirmed or not, our verifier catches 50 per check and 43 per diagram.
Without the third step it catches 58 and 31, and without the code 63 and 45.
The judge catches 43 per diagram, and DiagramIR 20 per check and 14 per diagram.
The left panel of Figure~\ref{fig:compare} uses the 58 confirmed wrong diagrams and the 58 correct diagrams that they were built from.
Of these correct diagrams, our verifier rejects 14, the version without the third step 26, the version without the code 17, the judge 6 and DiagramIR 25.
Of the wrong diagrams, our verifier rejects 40, the version without the third step 47, the version without the code 44, the judge 36 and DiagramIR 33.
For 8 of the 58 wrong diagrams and for 3 of the correct ones, the answer of the judge is not valid JSON and counts as no decision.
If we read only the verdict word of these answers, the judge catches 32 per diagram in place of 29, and the difference from our verifier stays not significant (\mbox{$p = .30$}).
Other versions of the two baselines catch no more.
A judge that receives the image of the diagram in place of the record catches 22 of the 58 per diagram, and a judge that answers the eight questions of DiagramIR from the record catches 29.
DiagramIR with GPT-5, one of the four LLMs of its own paper, in place of Claude Opus~5 catches 13 per check and 8 per diagram.
The released evaluator of DiagramIR has eight checks, four mathematical and four spatial; the paper of DiagramIR lists six of them.
With only its four mathematical checks, DiagramIR catches 11 per check; on the diagrams of the other LLMs it then rejects 35\% [29, 41] of the correct ones and 8 of the 24 wrong ones.

\section{Appendix C: Diagrams Drawn by Claude Opus~5}
\label{app:opus}

The experts rated 74 diagrams that Claude Opus~5 drew, and they found 73 correct and one wrong.
Of the 73 correct diagrams, our verifier rejects 13 (18\% [11, 28]).
Without the third step it rejects 37, and without the code 16.
The judge rejects none, and DiagramIR rejects 32.
No method rejects the one wrong diagram.

\section{Appendix D: Code Written by GPT-5 Mini}
\label{app:mini}

For the 120 properties of the third task, GPT-5 mini wrote code from the same prompt as Claude Opus~5.
The experts rate 25\% [17, 34] of its pieces as testing exactly what the property says, against 27\% [19, 37] for Opus~5.
Of the 120 pieces by GPT-5 mini, 22 are faithful, 89 are not faithful and 9 are undecided; for Opus~5 the counts are 29, 81 and 10.
In the 89 pieces the experts mark wrong logic (43 pieces), an ABSTAIN where the code could decide (43), a test on the wrong objects (39), a wrong tolerance (17) and a check that passes trivially (4).

\section{Appendix E: Agreement of Each Method With the Experts}
\label{app:kappa}

Table~\ref{tab:kappa} gives Cohen's $\kappa$ between the verdict of a method, rejected or accepted, and the verdict of the experts, wrong or correct.
It is computed without weights on the diagrams that the experts decided.

\begin{table}[!ht]
\centering
\setlength{\tabcolsep}{4pt}
\begin{tabular}{lcc}
\toprule
Method & Other LLMs & References \\
\midrule
Our verifier & 0.21 & 0.26 \\
\quad without the third step & 0.06 & 0.13 \\
\quad without the code & 0.20 & 0.23 \\
LLM judge & 0.35 & 0.35 \\
DiagramIR & 0.05 & 0.41 \\
\bottomrule
\end{tabular}
\caption{Cohen's $\kappa$ between each method and the experts, on the 213 decided diagrams of the three other LLMs and on the 125 decided reference diagrams (123 for DiagramIR).}
\label{tab:kappa}
\end{table}

We also ask how many of the diagrams that a method rejects are wrong.
Of all diagrams of the three other LLMs, 12.0\% [7.7, 16.5] are wrong.
Of the diagrams that our verifier rejects, 27.7\% [14.9, 40.6] are wrong.
This share is 14.1\% [8.1, 20.4] without the third step, 25.8\% [14.5, 37.2] without the code, 68.7\% [37.7, 93.9] for the LLM judge and 14.8\% [7.3, 22.8] for DiagramIR.
These shares are weighted like the rates of Table~\ref{tab:results}.

\section{Appendix F: Each Expert Alone}
\label{app:experts}

The results above use the verdicts after the disagreements were settled.
Here we use the verdicts of each expert alone.
The first expert confirms 56 of the 95 wrong diagrams that we built, and the second confirms 50.
Per check, our verifier catches 33 of the 56 and 29 of the 50, and DiagramIR catches 17 and 14.
Of the diagrams of the three other LLMs, the first expert finds 191 correct and 23 wrong, and the second 186 and 20.
Our verifier rejects 35 of the 191 and 34 of the 186 correct diagrams, and 10 of the 23 and 9 of the 20 wrong ones.
DiagramIR rejects 67 and 71 of the correct diagrams, and 11 and 7 of the wrong ones.
These counts are not weighted.

\section{Appendix G: The Second Expert}
\label{app:second}

The person whom we first recruited as the second expert returned a file for the first task that had been edited with an AI tool, which the instructions forbid.
We excluded it before any analysis of the ratings.
A new expert was recruited on the same day, and did all three tasks with the same material and in the same order.
The new expert started the first task when the first expert had finished most of it.
Each answer to a question of an expert went to both experts, and it only pointed to the written instructions.

\section{Appendix H: The Number of Diagrams in the Vacuity Test}
\label{app:vacuity}

\begin{figure}[!ht]
\centering
\includegraphics[width=0.95\columnwidth]{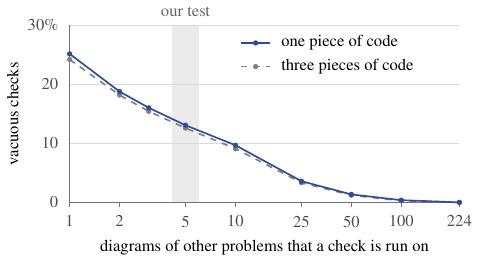}
\caption{The share of vacuous checks depends on the number of diagrams. A check is run on the reference diagram of its own problem and on those of the next $n$ problems, and it is vacuous if it returns PASS on all of them. Our test uses $n = 5$. No check passes on all 225 reference diagrams.}
\label{fig:vacuity}
\end{figure}

Figure~\ref{fig:vacuity} shows how the share of vacuous checks falls when a check is run on more diagrams of other problems.
With one other diagram in place of five the share is 25\%, and with 25 others it is 4\%.
A check that returns ABSTAIN or ERROR on one of the six diagrams does not count as vacuous.
The verifier does not use the result of this test: it removes no check.

\section{Appendix I: Details of the Data and the Samples}
\label{app:details}

\paragraph{The diagrams of DiagramIR.}
The set of DiagramIR has 208 plane diagrams (108 triangles, 74 rectangles and 26 circles) and 190 diagrams of solids.
Our reader handles the plane diagrams and the 35 solids that are built from two or more parts.
A record is valid if it passes fixed checks of its form: a plane record must hold a polygon or a circle, as its kind of diagram requires, with well-formed polygons and finite coordinates, and the boxes of a solid must match the boxes in its TikZ code.
The reader returns a valid record for 202 plane diagrams and 23 solids.

\paragraph{Earlier ratings of the reference diagrams.}
DiagramIR released the labels of its own raters for its diagrams, and two annotators rated the reference diagrams in an earlier check of ours.
An earlier rating has found a fault on a reference diagram if a label of DiagramIR marks a mathematical error or a label on the wrong element, or if one of our two annotators rejected the diagram.
This holds for 88 of the 225 reference diagrams.

\paragraph{The samples.}
The 40 reference diagrams without such a fault that the experts re-checked were drawn at random within each kind of shape.
We built the wrong diagrams from 65 of the 137 reference diagrams without such a fault; the 40 hold 12 of the 65, and the experts found all 12 correct.
Of the 40, the experts decided 39 and found 6 wrong.
Of the diagrams of the three other LLMs, the experts rated 72 per LLM: 36 on which a check fails under the vote of three pieces of code and 36 on which none fails, drawn at random and spread over triangles, rectangles and circles in proportion.
A check fails on 341 of the 561 diagrams, so the rated diagrams stand for different numbers of diagrams, and every rate on this set uses these weights.
The 40 problems of the first task are 16 triangles, 12 rectangles, 6 circles and 6 solids, drawn at random, and their rates are weighted by kind of shape to the 225 problems.
The 120 properties of the third task are 60 for which the code of the two LLMs gives different verdicts on the reference diagram and 60 for which it gives the same verdict; the shares are weighted back to the 747 and 1,717 properties of the two kinds.
The piece of code that the experts read was chosen at random among the pieces whose verdict on the reference diagram agrees with the majority of the three.
For 28 of the 120 properties it is the first piece, which the verifier uses.
Of these 28 pieces, the experts rate 4 as faithful and 21 as not faithful, and 3 are undecided.
Of the other 92 pieces, 25 are faithful, 60 are not faithful and 7 are undecided.
The two groups do not differ significantly (Fisher's exact test on the decided pieces, \mbox{$p = .21$}).

\paragraph{Settling the disagreements.}
For 91 of the 96 diagrams that were settled, the two experts give different verdicts; for the other 5 they give the same verdict but name another kind of defect.
The 17 pieces of code on which the experts disagree are 8 pieces by Claude Opus~5 and 9 by GPT-5 mini; 2 more pieces by Opus~5 are rated as ``cannot tell''.
The share of faithful pieces by Opus~5 is 25\% if its 10 undecided pieces count as not faithful, and 33\% if they count as faithful.

\paragraph{The verdicts of the checks.}
On the reference diagram of its own problem, 1,693 of the 2,366 checks return PASS (72\%), 304 FAIL (13\%), 354 ABSTAIN (15\%) and 15 ERROR.
The third step looks only at failed checks, so it removes no vacuous check; with it, the share of vacuous checks is 14.5\%.
For two problems the list of properties has a format error and could not be read; they have no checks, so the verifier accepts every diagram for them.
In our experiments the LLM answered for every diagram, because the version without code needs these answers; the verifier uses them only where a check fails.

\paragraph{Costs.}
Table~\ref{tab:cost} lists the costs of the calls to Claude Opus~5.
The properties and the code are written once for a problem, at about \$1.2 per problem.
A re-check is needed only for a diagram on which a check fails; these are 62\% of the diagrams of the other LLMs.

\begin{table}[!ht]
\centering
\setlength{\tabcolsep}{4pt}
\begin{tabular}{lr}
\toprule
Call to Claude Opus~5 & Cost \\
\midrule
Properties, all 225 problems & \$18 \\
Code, one piece per property & about \$245 \\
Code, three pieces per property & about \$735 \\
One re-check of a diagram & about \$0.06 \\
One call of the LLM judge & about \$0.02 \\
\bottomrule
\end{tabular}
\caption{Costs. The first three rows are for all 225 problems together, and the last two for one diagram.}
\label{tab:cost}
\end{table}

\paragraph{One piece of code or three.}
We also wrote three pieces of code per property and took a majority vote, without the third step.
Per check, 35 of the 58 wrong diagrams that we built are caught with three pieces and with one, the share of vacuous checks is 12.6\% with three pieces and 13.1\% with one, and 61\% of the correct diagrams of the other LLMs are rejected in both settings.
Of the wrong ones, 61\% [42, 78] are rejected with three pieces and 74\% [56, 89] with one.
Three pieces cost three times as much, about \$735 against \$245 for writing the code, and they leave fewer properties without a check: 58 against 156 of the 2,522.
Of the 156, 131 have code that was cut off at the limit of 8,000 tokens, 23 have no code within this limit, and 2 have code with a syntax error.

\paragraph{Long records.}
The judge and the third step read a record up to 6,000 characters.
Longer are 22 of the 225 reference records, 38 of the 561 records of the diagrams of the other LLMs, and 10 of the 95 records of the wrong diagrams that we built.

\section{Appendix J: Other LLMs and a Single Call}
\label{app:others}

\paragraph{Other LLMs as writers of the checks.}
GPT-5, GPT-5 mini and DeepSeek V4 Flash also wrote the properties and the code for all 225 problems, from the same prompts as Claude Opus~5 and with three pieces of code per property.
They list fewer properties: 1,027, 1,036 and 811, against 2,522 for Opus~5.
Under the vote of the three pieces, more of their checks fail on the reference diagram of their own problem: 24\%, 25\% and 31\%, against 13\% for Opus~5.
GPT-5 gave no list of properties that could be read for 21 problems, GPT-5 mini for 4 and DeepSeek V4 Flash for 3, against 2 for Opus~5.
The third step and all comparisons with the baselines use the verifier that Opus~5 wrote.

\paragraph{Properties and code in one call.}
For a sample of 40 problems, we also asked Claude Opus~5 for the properties and their code in one call per problem, with one piece of code per property.
For 3 problems the answer was cut off and could not be read.
For the other 37, the one call gives 7.1 checks per problem, against 10.8 for the two separate steps on the 40 problems.
The share of vacuous checks is about the same: 31 of 262 with one call and 48 of 433 with two steps.


\end{document}